\documentclass[aps,prl,reprint,10pt,raggedbottom,superscriptaddress,nofootinbib]{revtex4-2}
\usepackage{amsmath,amssymb,amsthm,microtype}
\usepackage[colorlinks=true,linkcolor=blue,citecolor=blue,urlcolor=blue]{hyperref}
\hypersetup{pdftitle={Exact POVM Steering Bound for High-Dimensional Werner States},pdfauthor={Yu-Xuan Zhang and Jing-Ling Chen}}
\makeatletter
\let\auto@bib@innerbib\@empty
\makeatother
\newtheorem{theorem}{Theorem}
\DeclareMathOperator{\Tr}{Tr}
\newcommand{\id}{\mathbb I}
\newcommand{\E}{\mathbb E}

\begin{document}
\title{Exact POVM Steering Bound for High-Dimensional Werner States}
\author{Yu-Xuan Zhang}
\affiliation{School of Physics, Nankai University, Tianjin 300071, People's Republic of China}
\author{Jing-Ling Chen}
\email{chenjl@nankai.edu.cn}
\affiliation{Theoretical Physics Division, Chern Institute of Mathematics, Nankai University, Tianjin 300071, People's Republic of China}
\date{\today}
\begin{abstract}
We determine the exact steering bounds of Werner states under arbitrary positive operator-valued measurements (POVMs) in every local dimension $d\geq 2$. The critical visibility is proved to be $1-1/d$, equal to the bound for projective measurements (PVMs). Furthermore, two copies of the critical Werner state can be steered using PVMs. To construct a local hidden-state (LHS) model at this critical point, we represent Bob's hidden pure state by the direction of a complex Gaussian vector. We reproduce Bob's conditional states for every POVM by assigning measurement outcomes to the same uniform ensemble of pure states, and use equality to rule out an LHS model for two copies. This result gives a complete answer to a long-standing open problem and sheds light on how noise limits what quantum measurements can reveal.
\end{abstract}
\maketitle
\raggedbottom

\emph{Introduction.---}
In 1935, Einstein, Podolsky, and Rosen used the ability to predict a distant particle's position or momentum to question whether the quantum state gives a complete description of physical reality~\cite{EPR}. Schr\"odinger then observed that Alice's choice of measurement determines which ensemble of states she prepares for Bob~\cite{Schrodinger}, even though all these ensembles give Bob the same average state~\cite{HJW}. He called this phenomenon ``steering'' but did not give a rigorous definition. In 2007, Wiseman, Jones, and Doherty gave such a definition by asking whether a single fixed ensemble of states for Bob can account for all the correlations between Alice's reports and Bob's observations~\cite{Wiseman,Jones,UolaReview}. Ruling out such an explanation allows Bob to verify entanglement even when he trusts only his own measuring device~\cite{QuintinoHierarchy,PRXReview}.

Since then, steering has been regarded as an important quantum resource. Its applications include quantum key distribution with one trusted device~\cite{Branciard,Gehring} and distinguishing quantum processes~\cite{Piani}. Optical experiments have tested steering with light beams~\cite{ReidTest,OuTest} and photon pairs~\cite{CavCriteria,Saunders,Bennet,Wittmann}. Experiments in higher dimensions have also studied its tolerance to noise for particular measurement settings~\cite{DesignolleHigh,QuHigh,SrivastavHigh}. This raises a fundamental and long-standing question: how much noise can a quantum state tolerate before it loses steering?

This question is closely related to the quantum measurements available to Alice. In a projective measurement (PVM), distinct outcomes correspond to orthogonal subspaces. A general positive operator-valued measurement (POVM) can have more outcomes than the system dimension and can probe nonorthogonal directions. For example, such a measurement can identify either of two known nonorthogonal pure states without error if an inconclusive outcome is allowed~\cite{Ivanovic,Dieks,Peres}. Adding noise to a POVM can make it possible to simulate it by randomly choosing a PVM and relabeling its outcome~\cite{Oszmaniec,Guerini,Kotowski}. Noise can also make several measurements jointly measurable, meaning that all of them can be simulated from one fixed measurement~\cite{Heinosaari,GuhneIncompat}. Alice's data then admit a hidden-state explanation for any shared state~\cite{QuintinoJoint,UolaMoroder,UolaJoint}.

Werner states give the noise question a simple one-parameter form. They mix the normalized antisymmetric state with white noise~\cite{Werner}. For two qubits, the question is how much white noise a maximally entangled singlet can tolerate before steering is lost. Along the line from white noise to the noiseless state, the critical visibility gives the fractional distance to the steering boundary~\cite{NguyenVu,NguyenGeometry,Waves}. Werner's 1989 construction gave a local model for projective measurements on certain entangled states~\cite{Werner}, and Barrett later extended this approach to general measurements on sufficiently noisy Werner states~\cite{Barrett}. In 2007, Wiseman, Jones, and Doherty proved that Werner's original model reaches the exact projective steering threshold in every dimension~\cite{Wiseman,Jones}. Subsequent work examined how much noise local models require~\cite{Almeida,Augusiak} and how to construct them numerically~\cite{Hirsch,CavalcantiAlgo,HirschWerner}.

POVMs describe the most general measurements allowed by quantum mechanics and include PVMs as a special case. In 2017, Werner asked whether this greater freedom allows steering of two-qubit Werner states to survive more noise and pointed out the extension to higher dimensions~\cite{OQP}. Nguyen \emph{et al.} found numerical evidence that the two thresholds agree for two qubits~\cite{NguyenPOVM}. In 2024, this equality was proved by Zhang and Chitambar~\cite{ZhangChitambar} and, independently, by Renner~\cite{Renner}. Both constructions rely on the geometry of the qubit Bloch sphere. For $d>2$, the available hidden-state models for general POVMs reached only visibilities below the projective threshold~\cite{Nguyen}. The fundamental question remaining is whether POVMs and PVMs give the same steering bounds for higher-dimensional Werner states.

In this work, we determine the steering bounds of Werner states in every local dimension $d\geq2$. Let $\eta$ be the weight of the antisymmetric state in its mixture with white noise. Then a single copy is steerable if and only if $\eta>1-1/d$. Thus POVMs and PVMs give the same steering bounds for Werner states. Furthermore, we show that two copies suffice to demonstrate steering by PVMs at this bound for every $d\geq3$. This extends the two-qubit result of Refs.~\cite{Critical,ChitambarZhangCopies}.

Using the ensemble description of Ref.~\cite{Waves}, we construct a local hidden-state (LHS) model for all POVMs at the PVM bound by representing Bob's hidden pure states as directions of complex Gaussian vectors. Since POVMs include PVMs, the critical visibility for POVMs cannot exceed the PVM bound, and our model attains it. For two copies, we directly construct an inequality satisfied by every LHS model that reproduces the single-copy basis measurements at the critical point. One joint two-outcome PVM violates this inequality for every $d\geq3$.

This paper is organized as follows. We first introduce LHS models and the steering inequality that gives the PVM bound. Then we construct the Gaussian vectors and use them to obtain the LHS model for arbitrary POVMs at the critical point. We prove two-copy steering at this point and conclude with a discussion of the results and open questions.

\emph{LHS models and the projective steering inequality.---}
We briefly recall LHS models and the known PVM steering bound for Werner states. For a bipartite state $\rho_{AB}$, Alice's measurement $M=\{M_a\}$ gives Bob the unnormalized conditional state $\sigma_{a|M}=\Tr_A[(M_a\otimes\id)\rho_{AB}]$. Its trace is the probability of outcome $a$.

Let $(\mu,\tau_\lambda)$ denote an ensemble of hidden states on Bob's side, and let $p_M(a|\lambda)$ be the probability that Alice reports outcome $a$ given $M$ and $\lambda$. The state admits an LHS model if and only if one can use a single ensemble for all measurements $M$ and choose the response probabilities so that
\begin{equation}
 \sigma_{a|M}=\int p_M(a|\lambda)\tau_\lambda\,\mu(d\lambda), \qquad \sum_a p_M(a|\lambda)=1.
 \label{eq:lhs}
\end{equation}
The state is steerable if no such model exists. A steering inequality is a bound on the observed statistics that holds for every LHS model. Its violation certifies steering.

In local dimension $d$, the Werner state is
\begin{equation}
 W_d(\eta)=(1-\eta)\frac{\id_{AB}}{d^2}+\eta\,\frac{\id_{AB}-F}{d(d-1)},
 \label{eq:werner}
\end{equation}
where $F$ exchanges the two systems and $\eta$ is the weight of the normalized antisymmetric state. To obtain the PVM bounds, we use the steering inequality of Wiseman, Jones, and Doherty~\cite{Wiseman,Jones}. Let Alice and Bob measure in the same uniformly chosen orthonormal basis $M=\{M_a\}_{a=1}^d$. The average probability that they obtain the same outcome is $\int\sum_{a=1}^d\Tr(M_a\sigma_{a|M})\,dM$.

If the state admits an LHS model, Eq.~\eqref{eq:lhs} gives the matching probability for fixed $M$ and $\lambda$ as a weighted average of Bob's outcome probabilities $\Tr(M_a\tau_\lambda)$. Alice minimizes it by reporting Bob's least likely outcome. Averaged over $M$, this minimum is $1/d^2$ for a pure hidden state and at least as large for a mixed state. Thus every LHS model satisfies
\begin{eqnarray}
 \int\sum_{a=1}^d\Tr(M_a\sigma_{a|M})\,dM\geq\frac{1}{d^2}.
 \label{eq:inequality}
\end{eqnarray}
If the measured average falls below $1/d^2$, the state admits no LHS model.

Substituting the Werner state of Eq.~\eqref{eq:werner} into the matching probability gives
\[
 \Tr(M_a\sigma_{a|M})=\Tr[(M_a\otimes M_a)W_d(\eta)]=\frac{1-\eta}{d^2}.
\]
Only the white-noise term contributes, since the antisymmetric state never gives matching outcomes in a common basis. Summing over the $d$ outcomes gives $(1-\eta)/d$ for every basis. This violates Eq.~\eqref{eq:inequality} whenever $\eta>\eta_*=(d-1)/d$.

In 1989, Werner constructed a local model for all PVMs at $\eta_*$~\cite{Werner}. Bob uses the Born rule for a uniformly distributed pure state, and for a basis measurement Alice reports the least likely outcome for that state. In 2007, Wiseman, Jones, and Doherty recognized that this construction gives an LHS model at $\eta_*$. Mixing with white noise extends the model to lower visibilities. Thus $\eta_*$ is the exact PVM steering bound.

Since PVMs already detect steering above $\eta_*$, it suffices to extend the LHS model at $\eta_*$ to all POVMs. We keep Werner's uniform ensemble of pure states and seek, for each POVM $M$, Alice's response probabilities $p_M(a|\lambda)$ satisfying
\begin{equation}
 \int p_M(a|\lambda)\tau_\lambda\,\mu(d\lambda)=\sigma_{a|M}=\frac{(d+1)p_a\id-M_a}{d^2},
 \label{eq:target}
\end{equation}
where $p_a=\Tr(M_a)/d$ is the probability of outcome $a$.

\emph{Construction of the Gaussian vectors.---}
To build the LHS model for all POVMs at the critical point, we first divide a Gaussian ensemble into groups. Let $\gamma(dz)=\pi^{-d}e^{-\|z\|^2}dz$ be the standard complex Gaussian distribution on $\mathbb C^d$. Let $P_a$ be the rank-one projectors onto a finite set of directions, with weights $p_a>0$ satisfying $\sum_a p_aP_a=\id/d$. We seek a label $A$ for a Gaussian vector $Z$ such that $\Pr(A=a)=p_a$. In group $a$ the mean squared projection must be $1/d$ along $P_a$ and $1+1/d$ in each perpendicular direction. We write $\E$ for expectation, so $\E[\,\cdot\mid A=a]$ is the average over group $a$. We require
\begin{equation}
 \E[ZZ^\dagger\mid A=a]=\id+\frac{\id}{d}-P_a.
 \label{eq:gaussian}
\end{equation}

We start each group with a small projection along its own direction, then use the same updates for all groups. For every step size $h>0$ the combined vectors are Gaussian. The group averages reach Eq.~\eqref{eq:gaussian} as $h\downarrow0$. Draw the label $a$ with probability $p_a$ and keep it. Draw a Gaussian vector $z$, repeating the draw until $\|P_a z\|^2<h$. Now stop with probability $1-e^{-h}$. Otherwise choose a direction $j$ with probability $p_j$. Taking the two signs with equal probability, set
\begin{equation}
 z'=z\pm\mathrm i\sqrt h\,\frac{P_jz}{\|P_jz\|}.
 \label{eq:update}
\end{equation}
This increases the squared projection along $P_j$ by $h$ and leaves the perpendicular components unchanged. The fraction is defined with probability one. Repeat the choice to stop or update, using fresh draws each time. Return the final vector $Z$ with its label $a$. If $N$ is the number of updates, then for $k=0,1,\ldots$ we have
\begin{equation}
 \Pr(N=k)=(1-e^{-h})e^{-kh},\qquad \E N=\frac{1}{e^h-1}.
 \label{eq:steps}
\end{equation}

We first check the distribution of the output when all groups are combined. Along a fixed direction $j$, the squared projection $X=\|P_jz\|^2$ of a Gaussian vector has density $e^{-x}$ for $x\geq0$. The starting draw with label $j$ samples the part with $X<h$. One update of a fresh Gaussian samples the part with $X\geq h$. Indeed, $X+h$ has the law of $X$ conditioned on $X\geq h$. The phase stays uniform because the update rotates it by a fixed angle at a given $X$ and sign, and the perpendicular components stay independent.

These parts have probabilities $1-e^{-h}$ and $e^{-h}$ for every $j$. Thus we can draw a Gaussian by choosing $j$ with weight $p_j$ and taking either its starting draw or one update of a fresh Gaussian. Apply the same description to the fresh Gaussian. Taking the upper part $k$ times and then the lower part gives a labeled starting vector followed by $k$ independent updates. These cases have exactly the probabilities in Eq.~\eqref{eq:steps}, so the output has distribution $\gamma$.

Now keep the label $a$ fixed. The initial squared projection along $P_a$ has mean $\E[X\mid X<h]=1-h/(e^h-1)$, and the perpendicular components retain their Gaussian distribution. In $z'z'^\dagger$ the terms linear in the sign cancel on averaging. Thus one update adds $hP_j$ to the matrix average, or $h\sum_jp_jP_j=h\id/d$ on averaging over directions. With the mean step count in Eq.~\eqref{eq:steps}, the final average is
\begin{equation}
 \E[ZZ^\dagger\mid A=a]=\id+\frac{h}{e^h-1}\left(\frac{\id}{d}-P_a\right).
 \label{eq:finite}
\end{equation}
As $h\downarrow0$, the factor $h/(e^h-1)$ tends to one. Since both marginals are fixed, the joint laws of $Z$ and $A$ have a weakly convergent subsequence. For each group the unnormalized contribution from $\|z\|>L$ is bounded by $\int_{\|z\|>L}\|z\|^2\gamma(dz)\to0$. Its matrix average therefore passes to the limit, giving Eq.~\eqref{eq:gaussian}.

\emph{The local hidden-state model at the critical point.---}
In the LHS model of Eq.~\eqref{eq:lhs}, Bob takes the direction of the Gaussian vector as his hidden state, and Alice reports its group as her outcome. To see why this works, first take a rank-one POVM $M_a=d p_aP_a$. Equation~\eqref{eq:target} requires outcome $a$ with probability $p_a$ and normalized state $(\id+\id/d-P_a)/d$. This is the matrix average of group $a$ in Eq.~\eqref{eq:gaussian}, divided by $d$.

Take $\lambda=z$ in Eq.~\eqref{eq:lhs}. To turn $zz^\dagger/d$ into a pure state times a probability weight, include its trace $\|z\|^2/d$ in Bob's sampling measure. His ensemble is
\begin{equation}
 \mu(dz)=\frac{\|z\|^2}{d}\gamma(dz),\qquad \tau_z=\frac{zz^\dagger}{\|z\|^2}.
 \label{eq:parent}
\end{equation}
The measure is normalized since $\E_\gamma\|Z\|^2=d$, and the direction remains uniform. Given $M$ and $z$, Alice reports $a$ with the group probability $p_M(a|z)=\Pr(A=a\mid Z=z)$. These probabilities sum to one. In the LHS integral the weight $\|z\|^2$ cancels the denominator of $\tau_z$, giving
\begin{equation}
 \begin{aligned}
 \int p_M(a|z)\tau_z\,\mu(dz)
 &=\frac{p_a}{d}\,\E[ZZ^\dagger\mid A=a]\\
 &=\frac{(d+1)p_a\id-M_a}{d^2}.
 \end{aligned}
 \label{eq:realization}
\end{equation}
The first equality collects the vectors labeled $a$, and the second uses Eq.~\eqref{eq:gaussian}. This is exactly $\sigma_{a|M}$ in Eq.~\eqref{eq:target}, whose trace is $p_a$. Bob thus uses one uniform ensemble for every $M$. Alice can use the ray alone by averaging her response over the length and phase at fixed ray.

For any finite POVM, split its effects into rank-one terms and add the responses for terms with the same outcome. For continuous outcomes, apply these finite models to successively finer bins. Represent the standard Borel outcome space inside $[0,1]$, extending the POVM by zero. The joint laws of the reported midpoints and Bob's rays have a subsequential limit by compactness. It keeps the same ray distribution, and the midpoint sums weighted by any continuous $g$ converge to $\int g(x)\sigma(dx)$. Thus the limit reproduces the conditional states for all outcome sets. The distribution of the outcome given the ray is Alice's response.

At lower visibilities $0\leq\eta<\eta_*$, Alice uses the critical response with probability $\eta/\eta_*$ and otherwise reports $a$ independently with probability $p_a$. Above $\eta_*$ the basis measurements already violate Eq.~\eqref{eq:inequality}. In the swap parameter $f=\Tr(FW_d)$ the bound is $f\geq-1+1/d+1/d^2$ on the full Werner family, including its separable part $f\geq0$~\cite{Werner}. We have proved the following result.
\begin{theorem}\label{thm:main}
For every $d\geq2$, a single copy of $W_d(\eta)$ admits an LHS model for all POVMs on Alice if and only if
\begin{equation}
 \eta\leq1-\frac1d.
 \label{eq:threshold}
\end{equation}
At equality the same uniform ensemble of pure states suffices for all POVMs.
\end{theorem}

\emph{Two-copy steering at the critical point in every dimension.---}
Suppose an LHS model could explain two copies at $\eta_*$. Let Alice measure $A_1$ in a basis and let Bob keep only $B_1$. The hidden marginals on $B_1$ must then reproduce equality in Eq.~\eqref{eq:inequality}. This forces the joint hidden states to be product states, a restriction we can test with one joint measurement.

To see this, recall that the mean least overlap of a pure state is $1/d^2$. A mixture can attain this value only if its eigenvectors of positive weight share a minimizing outcome for almost every basis. For two orthogonal eigenvectors $v,w$ of positive weight, choose a basis containing $w$ with all other vectors overlapping $v$. The outcome $w$ uniquely minimizes the overlap for $v$ and has probability one for $w$. Throughout a neighborhood of this basis the two have no common minimum. A mixed state therefore gives a strictly larger average.

Thus almost every hidden marginal on $B_1$ must be pure. A bipartite state with a pure marginal is a product state, so Alice's joint outcome can only select a mixture of product states on $B_1B_2$. Every such mixture has positive partial transpose on $B_2$. For every joint outcome and every $|\psi\rangle$, the model must therefore satisfy
\begin{equation}
 \langle\psi|\sigma_{a|M}^{T_2}|\psi\rangle\geq0.
 \label{eq:copyinequality}
\end{equation}

For $d\geq3$, let Alice measure $\{P,\id-P\}$, where $P$ projects onto $(|11\rangle+|22\rangle)/\sqrt2$. At $\eta_*$ the single-copy rule is $X\mapsto[c\Tr(X)\id-X]/d^2$, with $c=1+1/d$. Each marginal of $P$ equals $\id_2/2$ on the chosen levels. Applying the rule on both copies therefore gives $d^4\sigma_P=(c^2-c)\id_4+P$ on this four-dimensional subspace. There $P^{T_2}$ is half the swap, with eigenvalue $-1/2$ on $|\psi^-\rangle=(|12\rangle-|21\rangle)/\sqrt2$. Hence
\begin{equation}
 \begin{aligned}
 d^4\langle\psi^-|\sigma_P^{T_2}|\psi^-\rangle
 &=c^2-c-\frac12\\
 &=\frac{d+1}{d^2}-\frac12<0,\qquad d\geq3.
 \end{aligned}
 \label{eq:npt}
\end{equation}
This outcome violates Eq.~\eqref{eq:copyinequality} and proves steering. For $d=2$ the two-copy result is known~\cite{Critical,ChitambarZhangCopies}.

Finitely many settings suffice. Each setting imposes a closed condition on the prior over Bob's states, since weak limits preserve the sum of the outcome measures and their matrix integrals. The priors form a compact set, so some finite subset of the settings already has no common prior. Combining this with the single-copy model gives our second result.
\begin{theorem}\label{thm:two}
For every $d\geq2$, the minimum number of copies of $W_d(\eta_*)$ needed for steering from Alice to Bob is two. Projective measurements suffice. For $d\geq3$, Alice needs only finitely many bases on $A_1$ and one two-outcome joint PVM on $A_1A_2$.
\end{theorem}

\emph{Discussion and outlook.---}
We have determined the steering bounds of Werner states under arbitrary POVMs in every local dimension. At a white-noise fraction of $1/d$, allowing nonorthogonal directions and extra outcomes cannot recover steering on a single copy. At the same noise level, projective measurements on two copies reveal steering. Thus a hidden-state description can account for every measurement on a pair and still fail when two independently prepared pairs are measured together.

A qutrit pair illustrates how a POVM can change which states Alice prepares together. Alice uses four real unit vectors pointing from the center of a regular tetrahedron to its vertices. Their projectors $P_a$ give the effects $3P_a/4$. A basis projector contributing to any of these rank-one effects must lie on its ray. Since no two rays are orthogonal, random choices of bases cannot realize this POVM. At the bound, each outcome has probability $1/4$ and prepares a state with weights $1/9,4/9,4/9$, the smallest along the reported ray. A basis measurement can prepare each state separately. The same hidden ensemble explains all four preparations in the POVM. In dimension $d$, the corresponding example has $d+1$ unit vectors with pairwise inner product $-1/d$ and effects $dP_a/(d+1)$.

Werner's basis rule reports the least likely outcome for Bob. For the covariant POVM $M(dP)=d\,P\,\omega(dP)$, with $\omega$ uniform on rays, Alice may report any direction. She favors rays nearly perpendicular to Bob's hidden ray $R$ by using
\begin{equation}
 p_M(dP|R)=(d+1)(1-\Tr(PR))^{d(d-1)}\omega(dP).
 \label{eq:covariant}
\end{equation}
The mean overlap is $1/d^2$. By symmetry in $P$ and $R$ this is also Bob's conditional weight along $P$, as required at the bound. For a finite POVM the same function of overlap need not give probabilities summing to one. Our construction assigns the probabilities for all outcomes of the POVM together~\cite{Waves}. For finite outcomes one can even partition the rays so that the integral over each set gives the corresponding unnormalized conditional state~\cite{DWW}.

The conditional effects $d\,\sigma_{a|M}$ at the bound are all jointly measurable~\cite{UolaJoint}. Bob can obtain them from one measurement $G(dR)=d\,R\,\omega(dR)$ by reporting $a$ with probability $p_M(a|R)$, as Eq.~\eqref{eq:realization} shows. The model also gives Bell locality throughout the single-copy LHS interval. Alice uses her response probabilities, and Bob applies the Born rule to his hidden state. This reproduces the joint statistics for arbitrary local POVMs.

For two copies the dimension determines what Bob can see in a single conditional state. At the two-qubit bound every such state is separable. Steering arises because their product decompositions cannot all come from one ensemble~\cite{Critical}. For $d\geq3$ the joint outcome in Eq.~\eqref{eq:npt} already leaves Bob's particles entangled. It occurs with probability $1/d^2$, since Alice's joint marginal is $\id/d^2$. The local basis tests need just this one extra joint setting in all higher dimensions, although its entangled outcome becomes less frequent.

What are the two-copy steering bounds under PVMs and under POVMs~\cite{QuintinoCopies}? A finite test at $\eta_*$ still detects steering for visibilities slightly below it, by continuity and compactness of the finite-setting LHS assemblages. In this range the local basis score exceeds $1/d^2$, so mixed hidden marginals are allowed. Relating that excess to joint hidden states may help determine the bounds.

It also remains to choose the local bases in the two-copy test explicitly. What is the smallest number needed in each dimension when one joint PVM is available? For a proposed set of bases, semidefinite programming can test whether an LHS model exists~\cite{CavSDP} and give the steerable weight of the resulting assemblage~\cite{Skrzypczyk}.

\begin{acknowledgments}
This work is supported by the Quantum Science and Technology--National Science and Technology Major Project (Grant No. 2024ZD0301000), and the National Natural Science Foundation of China (Grant No. 12275136).
\end{acknowledgments}

\end{document}